# Solid tissue-mimicking phantoms with long-term photostability for PpIX fluorescence imaging systems

Yucheng Bian[1], Silvère Ségaud[1], Hélio M. Gil[2], Matthew Elliot[1,3], Jonathan Shapey[1,3], Tom Vercauteren[1], Graeme J. Stasiuk[2], Sebastien Ourselin[1], Yijing Xie[1,*]

[1]Reseach Department of Surgical and Interventional Engineering, School of Biomedical Engineering & Imaging Sciences, King’s College London, London SE1 7EH, United Kingdom;
[2]Reseach Department of Imaging Chemistry and Biology, School of Biomedical Engineering & Imaging Sciences, King’s College London, London SE1 7EH, United Kingdom;
[3]Department of Neurosurgery, King's College Hospital NHS Foundation Trust, London, United Kingdom

∗Corresponding author yijing.xie@kcl.ac.uk

## Abstract

**Objective:** Protoporphyrin IX (PpIX) fluorescence-guided glioma resection has been demonstrated to outperform white-light-guided surgery. Emerging quantitative approaches have attracted increasing attention for advancing PpIX fluorescence detection beyond human visual sensitivity. However, a standardised, long-term photostable tissue-mimicking phantom with PpIX characteristics for benchmarking and validating novel imaging systems remains unavailable. The goal of this work is to fill the evaluation gap to develop solid, long-term photostable fluorescent phantoms mimicking the optical properties of brain tumours. The fluorescence characteristics of PpIX in glioma are designed to assess and benchmark the sensitivity, detection limits, and quantitative performance of fluorescence imaging systems for PpIX detection.

**Methodology:** To assess the fluorescence detection sensitivity of imaging systems, the phantoms were fabricated based on two types of quantum dots (InP/ZnS QDs and CdSe/ZnS QDs) with varying concentrations to mimic the wide range of fluorescence characteristics of PpIX in glioma. To evaluate the fluorescence quantifying capability of a fluorescence imaging system, a set of CdSe/ZnS QD phantoms with a fixed QD concentration and varying optical properties were also developed. The fluorescence emission spectra of phantom samples were measured by a high-performance spectrofluorometer over a period of 12 weeks. Moreover, these phantoms were tested on an in-house developed multispectral fluorescence imaging system and a standard commercial surgical microscope.

**Results:** The developed QD phantom sets successfully mimicked the realistic optical properties of gliomas and other brain tumours at 635 nm, and simulated the fluorescence intensities of PpIX in different grades of gliomas. Both InP/ZnS and CdSe/ZnS QD phantoms demonstrated reliable linearity between QD concentration and fluorescence intensity, supporting their potential in sensitivity evaluation. CdSe/ZnS QD phantoms exhibited optimised long-term fluorescent photostability over 12 weeks. These phantoms were employed to evaluate the fluorescence detection of the in-house multispectral imaging system and the neurosurgical microscope.

**Significance:** Photostable and fluorescence-quantifiable QD phantoms were successfully developed and validated to mimic the optical properties of glioma and brain tumour tissues and the fluorescent characteristics of PpIX. To the best of our knowledge, this represents the first quantified long-term photostability study for QD phantoms. The proposed manufacturing protocol demonstrated high accuracy and reproducibility, suggesting its potential to produce standardised tissue-mimicking fluorescent phantoms.

# 1. Introduction

Brain tumours are among the most prevalent and challenging cancers globally, with over 300,000 new cases diagnosed annually (Ilic and Ilic, 2023). Gliomas account for 22.9% of these cases and remain difficult to resect completely due to their infiltrative nature and proximity to eloquent brain regions (Price et al., 2024). Fluorescence-guided surgery using 5-aminolevulinic acid (5-ALA) induced protoporphyrin IX (PpIX) has become standard clinical practice, as PpIX selectively accumulates in glioma tissue and fluoresces under 405 nm blue light excitation, thereby substantially enhancing intraoperative visualisation and tumour-brain contrast as compared to white-light-guided surgery. PpIX-guided glioma resection has been demonstrated to provide more accurate delineation of tumour margins, contributing to complete resections (Stummer et al., 2006). However, conventional clinical wide-field fluorescence systems typically rely on qualitative and subjective signal interpretation and can be inaccurate due to signal distortion introduced by the intrinsic tissue-specific optical properties, including absorption, scattering, and autofluorescence (Valdés et al., 2011).

To overcome the limitations of qualitative and subjective fluorescence interpretation, several quantitative fluorescence imaging techniques are being developed to improve the accuracy and reliability of intraoperative PpIX detection. Dual-band normalisation improves fluorescence accuracy by normalising the detected PpIX signal using reflectance measurements acquired at a nearby wavelength, effectively correcting for optical distortions caused by tissue heterogeneity (Valdés et al., 2012). Multispectral imaging (MSI) quantifies PpIX fluorescence by performing spectral unmixing across multiple wavelength channels, allowing for accurate isolation and quantification of the PpIX emission even under varying tissue optical conditions (Xie et al., 2017, Black et al., 2021). Additionally, Spatial frequency domain imaging (SFDI) enables quantitative fluorescence analysis by reconstructing tissue absorption and scattering coefficients from spatially modulated reflectance data, thereby compensating for the tissue-induced attenuation of the PpIX fluorescence signal (Sibai et al., 2019, Wirth et al., 2018, Gautheron et al., 2024). Recently, light-field imaging provides a novel intraoperative framework for the spatial quantification of fluorescence by simultaneously acquiring spatial and angular information, thereby reconstructing the 3D scene and enabling spatially fluorescence characterisation (Bian et al., 2025b).

The continued development and clinical translation of such advanced fluorescence imaging systems critically depend on robust and standardised evaluation methodologies to ensure imaging accuracy, reproducibility, and cross-platform comparability. A critical component of this evaluation framework is the use of tissue-mimicking optical phantoms. These phantoms provide well-controlled, reproducible testing environments that facilitate system optimisation, signal-to-noise ratio calibration, routine quality assurance, and inter-device performance comparisons (Cohen, 1979, Seltzer et al., 1988, Pogue and Patterson, 2006, Olsen and Sager, 1995, Pogue et al., 2024). Moreover, for regulatory clearance and clinical integration, phantoms are often required to validate the quantitative performance of imaging systems and ensure compliance with operational standards (Pogue and Patterson, 2006). Fluorescent phantoms play an essential role in benchmarking fluorescence sensitivity, specificity and spatial resolution. They can be tailored to replicate the optical properties of endogenous fluorophores (e.g. NADH, FAD) or exogenous contrast agents (e.g., porphyrins, cyanine dyes) (Durkin et al., 1993, Mang et al., 1993, Drezek et al., 2001). A reliable phantom is considered to exhibit long-term photostability, reproducibility in fabrication, and consistent, quantifiable fluorescence characteristics to support accurate imaging validation and clinical standardisation (Pogue and Patterson, 2006, Xie et al., 2017, Pogue et al., 2024).

Fluorescent phantoms typically consist of a base matrix, scattering agents, absorbers, fluorophore components, and optional additives; they are generally categorised as solid or liquid (De Grand et al., 2006, Dinh et al., 2023). While liquid phantoms offer ease of fabrication and reusability, their inherent limitations in portability and in mimicking anatomically complex structures significantly hinder their suitability as standardised references for the accurate calibration of fluorescence imaging systems (Walke et al., 2023, Cubeddu et al., 1997). Solid tissue-mimicking phantoms have been widely developed for the standardised evaluation and calibration of fluorescence imaging systems with mechanical stability and realistic optical characteristics. Commonly used base materials for solid phantoms include gel wax (Maneas et al., 2018), resin (Kanniyappan et al., 2020), silicone-based polymers such as PDMS (Christie et al., 2023, Kulmaganbetov, 2025), polyurethane (Anastasopoulou et al., 2016), and hydrogel formulations containing agarose, gelatine, and PVA (Pogue and Patterson, 2006, Ntombela et al., 2020, Jawli et al., 2024). These materials are chosen for their optical transparency, tuneable stiffness, and long-term stability. To simulate optical scattering, a variety of scattering agents are incorporated into the phantom matrix. Titanium dioxide ($TiO_2$) is the most prevalent due to its high refractive index and well-characterised scattering behaviour (Pogue and Patterson, 2006, Anastasopoulou et al., 2016, Maneas et al., 2018). Other scattering agents include aluminium oxide ($Al_2O_3$), silica microspheres, and glass beads, which allow for fine-tuning of the reduced scattering coefficient ($\mu'_s$) across visible and near-infrared wavelengths (Pogue and Patterson, 2006, Dann et al., 2021, Christie et al., 2023, Jawli et al., 2024). To generate absorption, materials such as India ink, carbon black, and various synthetic dyes are commonly used to match tissue-like absorption spectra (Dinh et al., 2023, Anastasopoulou et al., 2016). These formulations enable the construction of highly customizable phantoms that exhibit wavelength-dependent absorption and scattering properties, closely mimicking biological tissues. Furthermore, the integration of 3D printing into the design of a customizable solid phantom platform, as a geometrically optimised holder, has enabled precise modulation of their optical, structural, and fluorescent properties (Gibson et al., 2023). This advancement supports a wide range of quantitative evaluations for phantoms built on it, including fluorescence sensitivity assessment, depth-resolved imaging validation, and resolution testing (Gibson et al., 2023).

In the context of PpIX-simulating phantoms for fluorescence imaging systems, several solid and liquid phantoms have been developed and reported in previous literature. For liquid PpIX phantoms, Intralipid and milk are commonly used as scattering media, whilst haemoglobin and food colouring are widely used for providing absorption, with additives such as surfactant and autofluorescence agents (Marois et al., 2016, Sexton et al., 2013, Lu et al., 2020, Valdés et al., 2012). By contrast, solid PpIX phantoms are developed with similar ingredients for scattering and absorption, manufactured with gelatine gel or agarose gel as their base material (Markwardt et al., 2016). Dual-channel ICG/PpIX phantoms have been developed to investigate depth-resolved fluorescence sensing, providing methodological insights into separating superficial from deep signals (Kulkarni et al., 2025). However, a major limitation of using PpIX in phantom fabrication is its poor photostability, with fluorescence intensity dropping significantly within 10 minutes of illumination (Xie et al., 2017).

Recent studies have explored solid gel-wax-based phantoms embedded with quantum dots (QDs) as photostable PpIX surrogates, demonstrating potential for sensitivity validation and long-term stability (Emmanuel et al., 2025, Bian et al., 2025a). QDs, as hydrophobic semiconductor nanocrystals, are attractive due to their tunable emission (by adjusting their size and structure), narrow and bright fluorescence, broad excitation range, and resistance to photobleaching (Verlinden and Jones, 2007, Koole et al., 2014, Anastasopoulou et al., 2016, Gil et al., 2021). These features make them strong candidates for mimicking PpIX emission in brain tumours, although additional scatterers and absorbers are required to reproduce tissue optical properties (Santos et al., 2012). However, these early prototypes did not rigorously evaluate long-term stability or establish a quantitative relationship between QD concentration and fluorescence intensity, limiting their utility for defining detection thresholds.

To fill this critical evaluation gap, this study aims to develop a solid fluorescent phantom that replicates the optical properties of brain tumours while providing long-term fluorescence stability and reproducible fabrication. Specifically, this work addresses: (1) the quantitative relationship between fluorescence intensity and QD concentration with the presence of scattering and absorption agents, (2) fluorescence stability over 12 weeks, representing, to our knowledge, the longest systematic stability evaluation reported for fluorescence phantoms, (3) the correlation between fluorescence intensity and tissue optical properties, and (4) the application of the phantom using an in-house MSI system. This phantom will establish sensitivity, accuracy, noise floor and saturation of detecting fluorescence, and fluorescence quantification benchmarking. Furthermore, it provides a reproducible platform for cross-system benchmarking and a methodological framework for standardising fluorescence phantom development.

# 2. METHOD

## 2.1 Determination of phantom compositions

We developed three sets of tissue-mimicking phantoms incorporating two types of QDs: indium phosphide/zinc sulphide (InP/ZnS) and cadmium selenide/zinc sulphide (CdSe/ZnS). These QDs were chosen for their fluorescent characteristics because they closely resemble those of PpIX, specifically exhibiting similar excitation and emission peaks around 405 nm and 635 nm, respectively. These spectral features aligned with the characteristic fluorescence profile of PpIX, as reported in previous studies (Stummer et al., 1998, Valdes et al., 2019), and illustrated in Fig.S1 (a) and (b) (supplementary figure 1). The primary objective was to systematically evaluate the feasibility of these QDs for fabricating long-term photostable phantoms that closely replicate the fluorescence spectral characteristics of PpIX. To provide the phantom with a stable physical structure, we chose to manufacture the phantom with gel wax, a transparent solid material, which has been proven to be a suitable base matrix for this purpose (Maneas et al., 2018). To match the realistic optical properties of brain tumours, titanium dioxide ($TiO_2$) was used as a scatterer due to its low cost and good solubility in the matrix material, and carbon black ink served as the absorber to tune the absorption property (Pogue and Patterson, 2006, Maneas et al., 2018).

The first set of phantoms were designed using InP/ZnS QDs, a laboratory-engineered fluorophore optimised for biomedical applications due to its significantly lower toxicity compared to cadmium-based alternatives (Gil et al., 2024). The QD concentrations were varied from 0 to 1000 nM/ml, as shown in Fig.S1 (c), to reproduce the fluorescence intensity of PpIX measured from gliomas of different histopathological grades. Specifically, PpIX fluorescence in human glioma has been reported to range from approximately $0.75 \times 10^5$ to $8 \times 10^5$ photon counts at a wavelength of 635 nm, as measured from freshly excised patient glioma specimens using the same measurement method and parameter setting as presented in this work (Ségaud et al., 2024). These phantoms were further designed to match the optical properties of glioma tissue at 635 nm wavelength, as measured by Gebhart et al. (Gebhart et al., 2006), by incorporating a scattering agent, $TiO_2$ (Titanium (IV) oxide, 248576, Sigma-Aldrich) at a concentration of 2.0 mg/ml, and an absorber, carbon black ink (BKCJ1860, Caligo Safe Wash Relief Ink Black, Cranfield) 0.050 mg/ml. By mimicking both fluorescence intensity and optical characteristics, this phantom set provided a robust platform for evaluating the clinical feasibility of InP/ZnS QDs as PpIX surrogates in fluorescence imaging.

A second set of phantoms were fabricated using a commercially available batch of CdSe/ZnS quantum dots (CdSe/ZnS-625, 25 mg/mL in hexane, Mesolight), selected for their extensively characterised fluorescence stability (Hyldahl et al., 2009). As a widely studied core–shell structure, CdSe/ZnS quantum dots exhibited markedly improved photostability due to their passivated surface trap states protecting the CdSe core from oxidative and photochemical degradation (Grabolle et al., 2008, Fu et al., 2017). This structural stability ensured consistent and long-lasting fluorescence output, making these QDs particularly well-suited for use in calibration phantoms that require reliable optical performance over extended durations. The optical properties of these phantoms were kept consistent with those in the first set, while QD concentrations were varied from 0 to 0.0125 mg/ml, as shown in Fig.S1 (d).

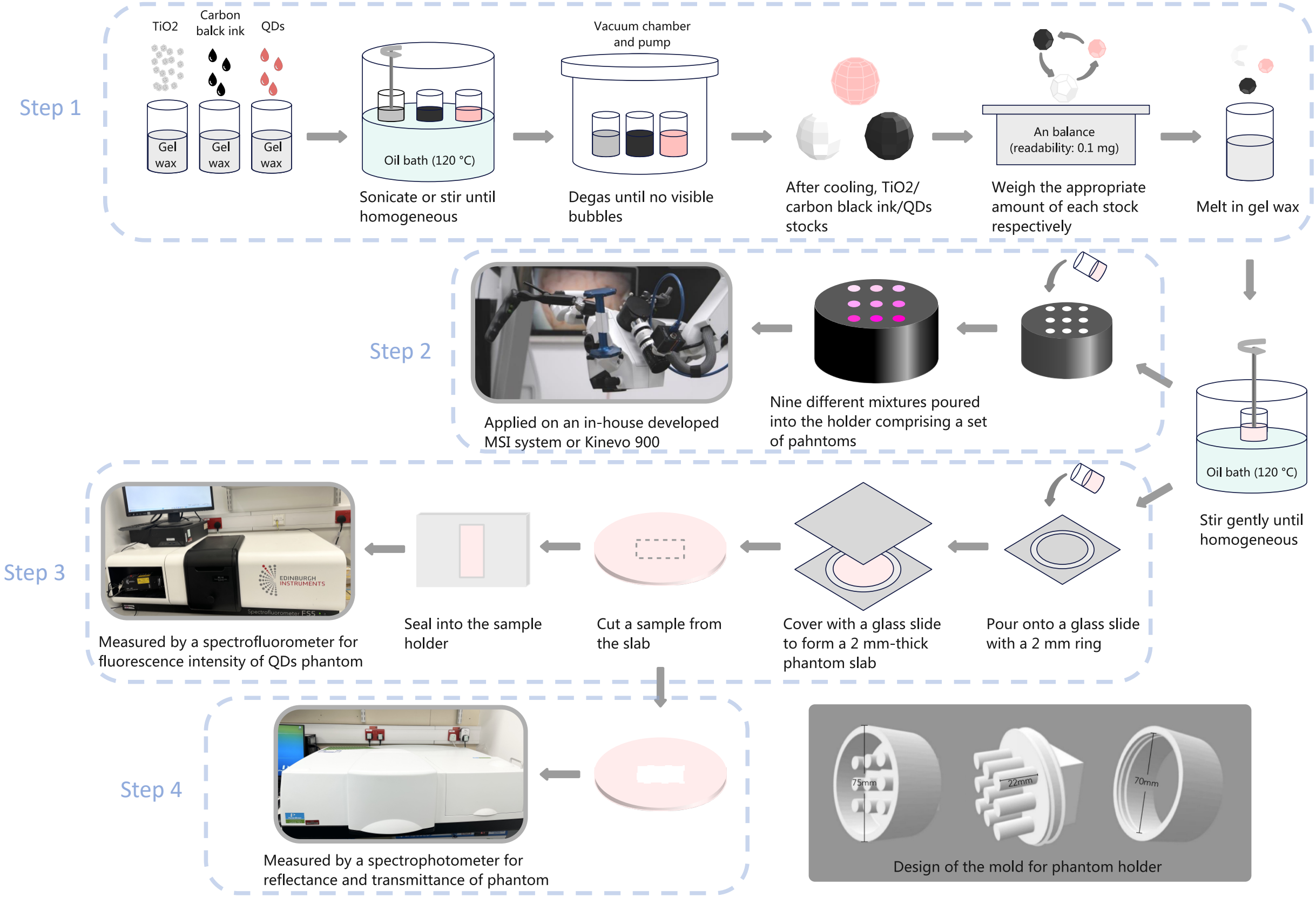

Fig. 1 Schematic of the phantom fabrication and measurement workflow, including the 9-well phantom layout and representative samples, alongside the 3D design of the phantom holder mould consisting of an outer cylinder and a nine-column base.

To further investigate the interaction between tissue optical properties and fluorescence intensities in QD tissue-mimicking phantoms, a third set of phantoms were developed with a fixed concentration of CdSe/ZnS QDs (0.0050 mg/ml), and systematically varied $TiO_2$ and carbon black ink concentrations, as shown in Fig.S1 (e). Specifically, $TiO_2$ concentrations were set at 0.5 mg/ml, 3.0 mg/ml, and 5.5 mg/ml, while carbon black ink concentrations were set at 0.005 mg/ml, 0.040 mg/ml, and 0.075 mg/ml. These values were selected to encompass the range of optical properties reported for brain tumours in the literature (Bevilacqua et al., 1999, Yaroslavsky et al., 2002, Gebhart et al., 2006, Shapey et al., 2022). This experimental design allowed for a detailed analysis of how varying scattering and absorption coefficients influence QD fluorescence intensity and provided an effective platform for testing fluorescence imaging systems' ability to quantify fluorescence.

## 2.2 Manufacture procedure

In this project, all phantom fabrication followed a standardised protocol to ensure consistency, as shown in Fig.1. The fabrication process began with the preparation of stock solutions for each agent. The scattering agent ($TiO_2$), absorber (carbon black ink), and fluorophore (QDs) were first prepared as gel wax-based stocks instead of being directly weighed and added to the phantom matrix, as described in step 1 in Fig.1. This method was more accurate than the latter one because the mass of these agents in each phantom was extremely small, making it difficult to control measurement errors. Taking Set 3 as a representative example, the stock concentrations were 0.1 mg/ml for CdSe/ZnS QDs, 10 mg/ml for $TiO_2$, and 0.5 mg/ml for carbon black ink. Each agent was weighed separately and dissolved into gel wax in an oil bath heated to 120 °C. This temperature was chosen to ensure complete dissolution of the gel wax while avoiding overheating that could destroy the physical structure of QDs. $TiO_2$ and carbon black ink stocks were stirred using a sonicator to ensure uniform dispersion, whereas the QDs stock was manually stirred instead of sonicated to prevent oxidation, which could lead to fluorescence quenching.

Once mixed, each stock solution was degassed under vacuum until no visible air bubbles remained. After cooling, the gel wax-based stocks were weighed using a precision balance with 0.1 mg readability to calculate their densities. These density values were then used to precisely calculate the required mass of each component for different phantom formulations. During phantom fabrication, specific amounts of each stock were weighed according to the target concentrations. These components were combined in a single beaker and heated to 120 °C, followed by thorough manual stirring until a homogeneous solution was obtained.

The phantom holder with 9 wells was made of gel wax and a high concentration of oil-based black ink (1 mg/ml) to prevent light interference of QDs between neighbouring wells. The mould of the phantom holder was composed of two parts: an outer cylinder and a base with nine columns, with a screw-on structure to connect them, as shown in Fig.1. The mould was designed in a cloud-based CAD platform (Onshape) and printed by a 3D printer using the fused deposition modelling method and polylactic acid (PLA) as the printing material. The prepared mixture, at approximately 90 °C, was poured into the wells of the black phantom holder, as shown in step 2 in Fig.1. At this temperature, the mixture remained in a liquid state while preventing the melting of the gel wax-based holder (melting point: 65–75 °C). This process was repeated for all nine wells within each phantom set.

The prepared remaining mixture was then cast into a 2 mm-deep mould ring and covered with a ground glass plate to form a solid slab with a uniform thickness of 2 mm, as shown in step 3 in Fig.1. A 20 mm × 10 mm phantom sample was cut from the slab and encapsulated in a custom-designed solid phantom holder for fluorescence intensity measurement using a spectrofluorometer. The remaining portion of the phantom slab was used for the measurement of its reflectance and transmittance with a spectrophotometer, as described in step 4 in Fig.4.

To ensure long-term fluorescence stability, all of phantoms, samples and slabs were stored in custom-designed cylindrical containers 3D-printed from PLA. These containers were placed in vacuum-sealed bags to minimise exposure to oxygen and moisture and were stored in a dark environment until use. This protocol was designed to ensure the reproducibility of phantom fabrication and enabled precise control over optical and fluorescence properties, making these phantoms suitable for fluorescence imaging system calibration, sensitivity assessment, and performance benchmarking.

## 2.3 Assessment of phantoms’ optical properties

A commercially available dual-beam spectrophotometer (Lambda 750, Perkin Elmer, USA) equipped with a 100 mm integrating sphere was employed to measure the reflectance (R) and transmittance (T) spectra of the phantom slabs over the wavelength range of 400–1000 nm using an integrating sphere-based measurement method. The dimensions of the standard reflectance port were 17 mm × 22 mm, while the transmittance port dimensions were 11 mm × 24 mm. The experimental setup was validated using a standard tissue-mimicking optical phantom, as well as various brain tissues that had been previously characterised with the same instrument, employing the standard sample reflectance and transmittance ports (Shapey et al., 2022, Bahl et al., 2024).

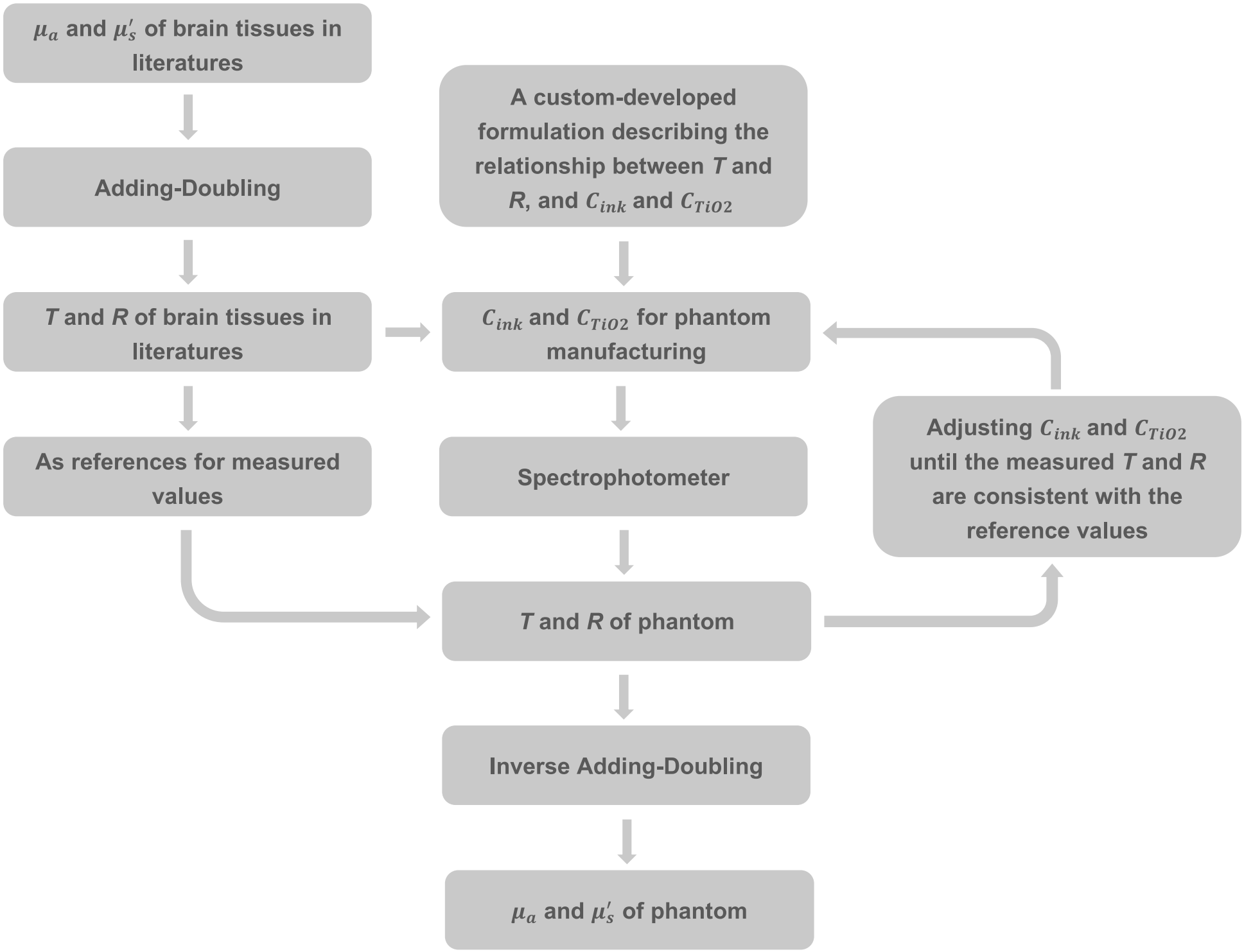

Fig. 2 Workflow for determining the optical properties of phantoms. The absorption ($\mu_a$) and reduced scattering ($\mu_s'$) coefficients of brain tumours were used in the adding–doubling method to calculate the target transmittance (T) and reflectance (R). The concentrations of carbon black ink and $TiO_2$ in the phantom fabrication process were adjusted to match these reference values. The measured T and R of the phantom samples were obtained using a spectrophotometer, and the inverse adding–doubling method was applied to calculate the corresponding $\mu_a$ and $\mu_s'$ values of the phantoms.

In this study, transmittance and reflectance measurements were performed at three different locations on each phantom slab to evaluate its homogeneity. Considering the measurement window size of the spectrophotometer and the requirement to avoid repeated measurements at the same location on the slab, all phantom slabs used for T and R measurements were fabricated as thin discs with a diameter of 60 mm and a thickness of 2 mm. These slabs were placed directly onto the transmittance and reflectance ports for measurement.

The T and R at 635 nm measured from the phantom slabs were compared with reference values for brain tissue reported in the literature (Bevilacqua et al., 1999, Yaroslavsky et al., 2002, Gebhart et al., 2006, Shapey et al., 2022). These reference T and R spectra were derived from the $\mu_a$ and $\mu_s'$ values documented in previous studies, calculated using the Adding–Doubling (AD) method (Prahl et al., 1993). Such comparisons were repeatedly employed to iteratively adjust the concentrations of $TiO_2$ and carbon black ink in the phantom formulations, thereby ensuring that their optical properties closely matched those of brain tissue.

The overall measurement procedure for the phantoms’ optical properties is illustrated in Fig.2. To determine the optical properties of the manufactured phantom, including absorption coefficient ($\mu_a$) and reduced scattering coefficient ($\mu_s'$), the Inverse Adding Doubling (IAD) method developed by Prahl et al. was applied. The IAD method used measured reflectance and transmittance spectra of each phantom slab (Prahl, 2011, Tao et al., 2024). The input parameters for the IAD algorithm were defined based on a fixed refractive index of gel wax ($n = 1.40$), a slab thickness of $t = 2.0$ mm, and an anisotropy coefficient of $g = 0.85$, which was consistent with previous studies on brain tissue (Yaroslavsky et al., 2002, Gebhart et al., 2006, Jones and Munro, 2018, Shapey et al., 2022). The mean values of $\mu_a$ and $\mu_s'$ were calculated based on three independent integrating sphere measurements of R and T for each phantom slab.

## 2.4 Evaluations of phantoms’ fluorescence performances

A commercial spectrofluorometer (FS5, Edinburgh Instruments) was employed to measure the fluorescence intensity of the phantom slabs over the wavelength range of 450–800 nm, using an excitation wavelength of 405 nm. The 10 mm × 5 mm sample cut from each slab was placed in a custom-designed sample holder. To minimise oxygen exposure, the sample was sealed in the sample holder with a small amount of Pertex mounting medium and was enclosed between two coverslips. All samples were stored under conditions preventing air and light exposure and were measured at room temperature. Prior to fluorescence measurements, both sides of each slab were exposed to blue light (405 nm) for 10 minutes (further detail in Section 4.2). In each measurement session, fluorescence intensity was recorded at four different locations on both sides of each sample to ensure spatial consistency.

## 2.5 Applications on quantitative fluorescence imaging systems

To assess the performance and practical utility of the developed phantoms, we integrated them into a multimodal imaging workflow comprising a custom-built MSI system and a commercial neurosurgical microscope (Kinevo 900, Carl Zeiss), as shown in Fig.1. MSI has emerged as a promising PpIX quantification technique by capturing fluorescence emission across multiple narrow spectral bands, enabling spectral unmixing and quantitative analysis of fluorophore signals (Schulz et al., 2012, Xie et al., 2019). This allows for improved discrimination of PpIX fluorescence from background tissue interference, thereby enhancing tumour detectability in complex intraoperative environments (Schulz et al., 2012, Stummer et al., 2008, Xie et al., 2019). In this project, the customised MSI system was equipped with a snapshot-type multispectral camera (Toucan, Silios), which incorporates a CMOS sensor and a pixelated optical filter array, capable of capturing 10 discrete spectral wavelength bands (wv) spanning the 400–900 nm range with individual bandwidths of 30–60 nm. Raw images were acquired at a spatial resolution of 2048 (w) × 2048 (h) pixels, with a maximum frame rate of 65 Hz. Phantom imaging was performed under controlled illumination conditions, and each raw image was postprocessed to form a 3D data cube of 512 (w) × 512 (h) pixels × 10 (wv) bands and a reconstructed RGB image. Fluorescence signals were quantified at the 653 nm band from the 3D data cube, and red channel from the RGB image, corresponding to the emission peak of PpIX.

To further evaluate the applicability of the phantoms in a clinically relevant setting, additional validation experiments were conducted using the Kinevo 900, a commercial neurosurgical microscope equipped with the integrated BLUE400 blue-light fluorescence imaging module. Imaging was carried out under standardised clinical configurations, with constant illumination intensity, working distance, and magnification settings. The phantoms were centrally positioned within the microscope's field of view, and a calibrated white reference tile (CALB512, Calibrite) was used to normalise image brightness and colour balance. This configuration enabled a reproducible and quantitative assessment of fluorescence sensitivity, including both the minimum detectable fluorescence signal (noise floor) and the upper detection limit (saturation threshold), under conditions simulating the intraoperative environment.

All measurements were performed under identical experimental conditions. The microscope was positioned at a fixed working distance of 300 mm from the phantom surface and operated at a 1.8× zoom magnification. The measured fluorescence intensities were linearly fitted with QD concentrations to evaluate the system’s capability for fluorescence quantification. In addition, the signal-to-noise ratio (SNR) was calculated to assess the system’s fluorescence detection limits (Pogue et al., 2024). The SNR was calculated by measuring the well with zero fluorophore concentration as a mean background value($S_B$), mean fluorescence intensity of each well ($S_I$), and standard deviation of the background well ($\sigma(S_B)$), using the following equation (Kanniyappan et al., 2020, Zhu et al., 2014).

$$SNR = \frac{S_I - S_B}{\sigma(S_B)}$$

# 3. Results

## 3.1 Developments of moulds, phantoms, and sample slabs

The 3D-printed mould exhibited a stable mechanical structure and was reused multiple times, as shown in Fig.S2 (a) and (b) (supplementary figure 2). The phantom holder met the experimental requirements, providing a robust mechanical framework while effectively isolating fluorescence interference between wells. By pouring a QD mixture into the mould, the phantoms were successfully fabricated, as shown in Fig.3 (a). When exposed to blue light, the first set of phantoms containing InP/ZnS QDs displayed varying shades of red emission, which corresponded to different QD concentrations within the phantoms, as shown in Fig.3 (b). After cooling, the phantom samples, formed as slabs from the prepared mixtures, were cut into appropriate shapes and stored in the customised phantom holders, as shown in Fig.3 (c-d), for subsequent fluorescence intensity measurements by a spectrofluorometer. The photos of phantoms under blue light illumination as shown in Fig.3 (b,d) were taken using a mobile phone camera with a longpass filter with 532 nm cut-on wavelength (LG3, Thorlabs).

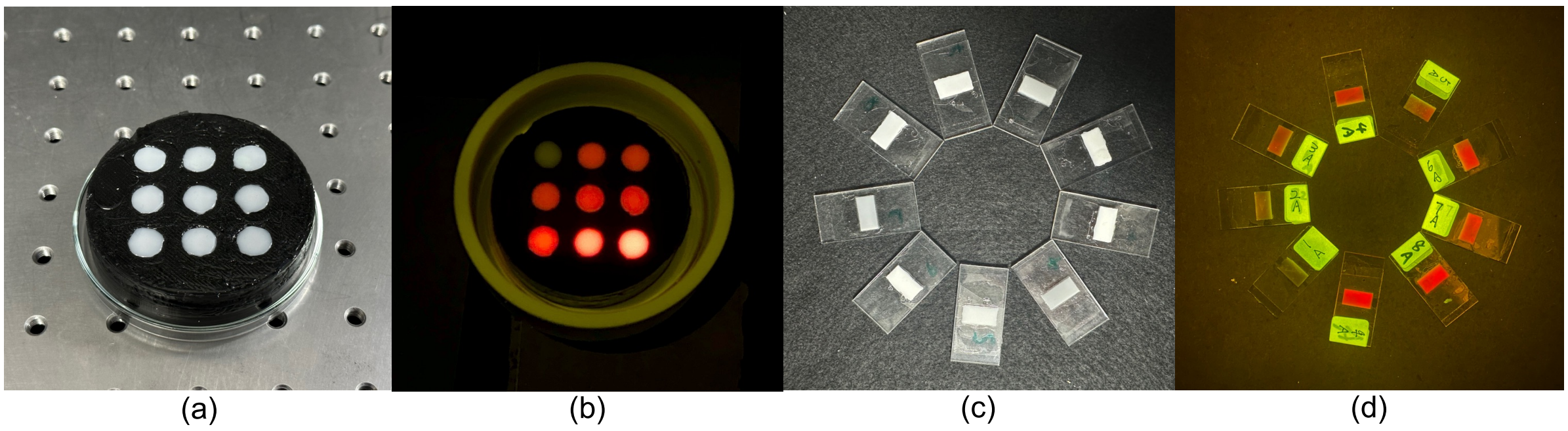

Fig. 3 (a) Set 1 of phantoms (with varying InP/ZnS QDs concentrations) emitted different levels of fluorescence under blue-light excitation. (b) Set 1 of phantoms (with varying InP/ZnS QDs concentrations) were imaged under white-light illumination. (c) Samples from Set 3 (with consistent CdSe/ZnS QDs concentration) under white light. (d) Samples from Set 3 (with consistent CdSe/ZnS QDs concentration) emitted fluorescence when exposed to blue-light excitation. A longpass filter with 532 nm cut-on wavelength was used when taking photos of (b) and (d).

## 3.2 Measurement for optical properties of phantoms

The QD concentrations and resulting optical properties of the three phantom sets are summarised in Table 1. By using the IAD method, the optical properties of phantom set 1 and set 2 were calculated from the reflectance and transmittance measurements. For these glioma-mimicking phantoms, the absorption coefficient and reduced scattering coefficient were 0.11 $mm^{-1}$ and 2.19 $mm^{-1}$, as shown in Table 1, respectively, which closely aligned with literature values ($\mu_a$ = 0.10 $mm^{-1}$ and $\mu_s'$ = 2.15 $mm^{-1}$) (Gebhart et al., 2006). This indicates that these phantoms can mimic the realistic optical properties of glioma at a wavelength of 635 nm.

**Table 1** Compositions of the three sets of phantoms, including QD concentration, absorption coefficient ($\mu_a$), and reduced scattering coefficient ($\mu_s'$).

| | Set 1 (InP/ZnS QDs) | Set 2 (CdSe/ZnS QDs) | Set 3 (CdSe/ZnS QDs) |
| --- | --- | --- | --- |

| | $C_{QDs}$ (nM/ml) | $\mu_a$ ($mm^{-1}$) | $\mu'_s$ ($mm^{-1}$) | $C_{QDs}$ (mg/ml) | $\mu_a$ ($mm^{-1}$) | $\mu'_s$ ($mm^{-1}$) | $C_{QDs}$ (mg/ml) | $\mu_a$ ($mm^{-1}$) | $\mu'_s$ ($mm^{-1}$) |
|---|---|---|---|---|---|---|---|---|---|
| Well 1 | 0 | 0.11 | 2.19 | 0 | 0.11 | 2.19 | 0.005 | 0.02 | 0.63 |
| Well 2 | 400 | 0.11 | 2.19 | 0.00025 | 0.11 | 2.19 | 0.005 | 0.01 | 3.34 |
| Well 3 | 450 | 0.11 | 2.19 | 0.00125 | 0.11 | 2.19 | 0.005 | 0.01 | 6.18 |
| Well 4 | 550 | 0.11 | 2.19 | 0.0025 | 0.11 | 2.19 | 0.005 | 0.07 | 0.64 |
| Well 5 | 600 | 0.11 | 2.19 | 0.00375 | 0.11 | 2.19 | 0.005 | 0.08 | 3.28 |
| Well 6 | 700 | 0.11 | 2.19 | 0.005 | 0.11 | 2.19 | 0.005 | 0.07 | 5.87 |
| Well 7 | 800 | 0.11 | 2.19 | 0.0075 | 0.11 | 2.19 | 0.005 | 0.12 | 0.59 |
| Well 8 | 900 | 0.11 | 2.19 | 0.01 | 0.11 | 2.19 | 0.005 | 0.13 | 3.06 |
| Well 9 | 1000 | 0.11 | 2.19 | 0.0125 | 0.11 | 2.19 | 0.005 | 0.14 | 6.36 |

As shown in Fig.4, the blue area was reconstructed from the $\mu_a$ and $\mu_s'$ values of the blue dots, which corresponded to the measured optical properties of this set of phantoms. The yellow dots represented literature-reported optical properties of various brain tumours, which together formed the orange-shaded area. It was evidenced that the absorption and reduced scattering coefficients of phantom set 3, that were mimicking various types of brain tumours, encompassed the full range of clinically measured values reported in the literature (Bevilacqua et al., 1999, Yaroslavsky et al., 2002, Gebhart et al., 2006, Shapey et al., 2022). Furthermore, the small error bars ($\mu_a$ offset: –0.005 to +0.004 $mm^{-1}$; $\mu_s'$ offset: –0.208 to +0.357 $mm^{-1}$.) observed in the measured optical properties of all phantoms confirmed that the phantoms were uniformly mixed during fabrication, ensuring consistency in their optical characteristics. Additionally, in the third set of phantoms mimicking different brain tumours, the absorption coefficient of phantoms with the same $TiO_2$ concentration increased linearly with the concentration of carbon black ink, as shown in Fig.5 (a–c). For the phantoms with the same concentration of carbon black ink, the reduced scattering coefficient increased linearly with $TiO_2$ concentration, as shown in Fig.5 (d–f).

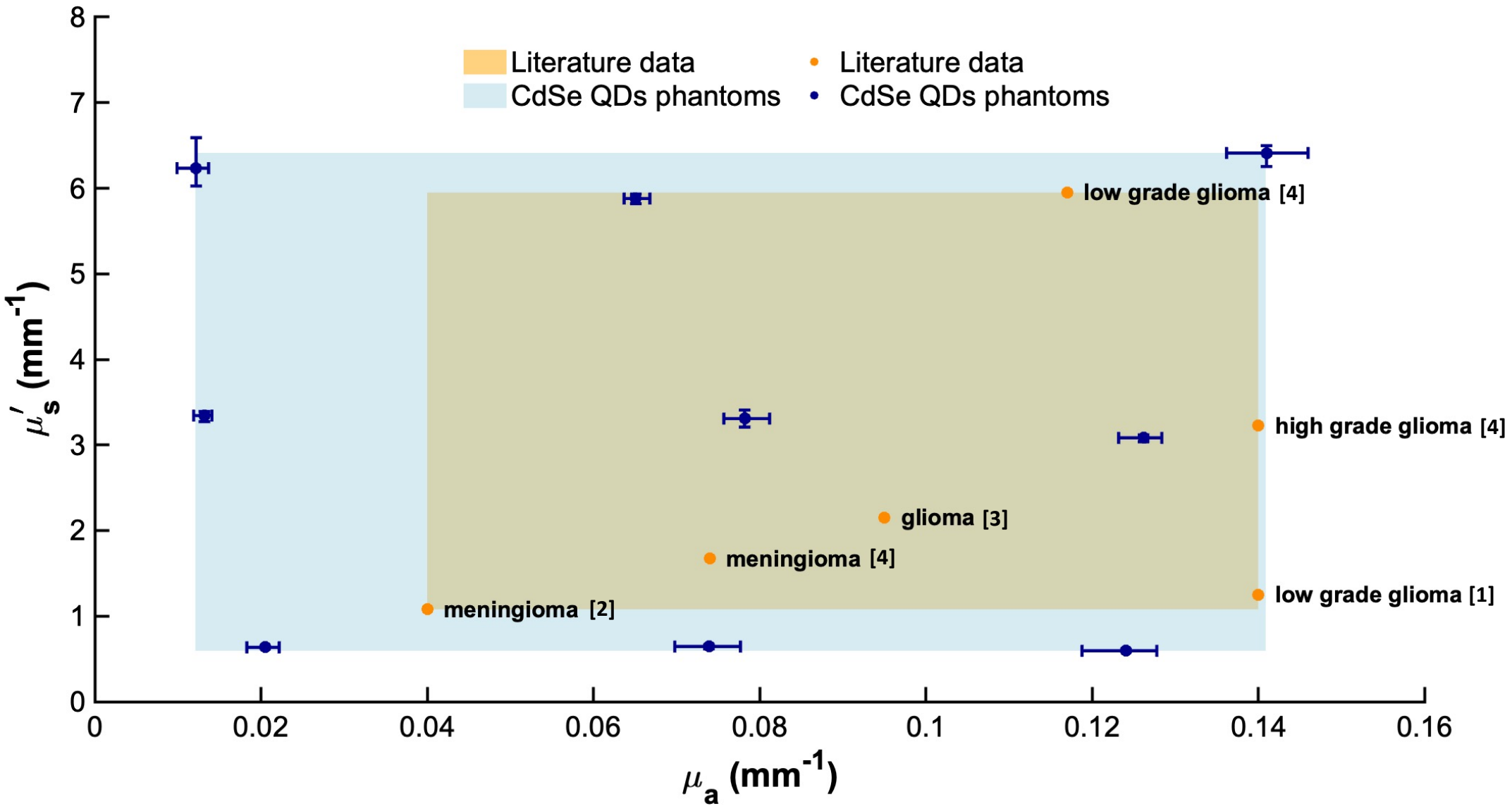

Fig. 4 Optical property map at 635 nm showed the absorption ($\mu_a$) and reduced scattering ($\mu_s'$) coefficients of brain tumours reported in the literature (orange area) (Bevilacqua et al., 1999 [1], Yaroslavsky et al., 2002 [2], Gebhart et al., 2006 [3], Shapey et al., 2022 [4]) and those of the third set of phantoms mimicking different brain tumours (blue area). The small error bars indicated consistent measurements across three different areas of the phantom slabs, reflecting uniform mixing during fabrication. Notably, the blue area fully encompassed the orange region, indicating that this set of phantoms effectively covered and represented the range of optical properties observed in real brain tumours.

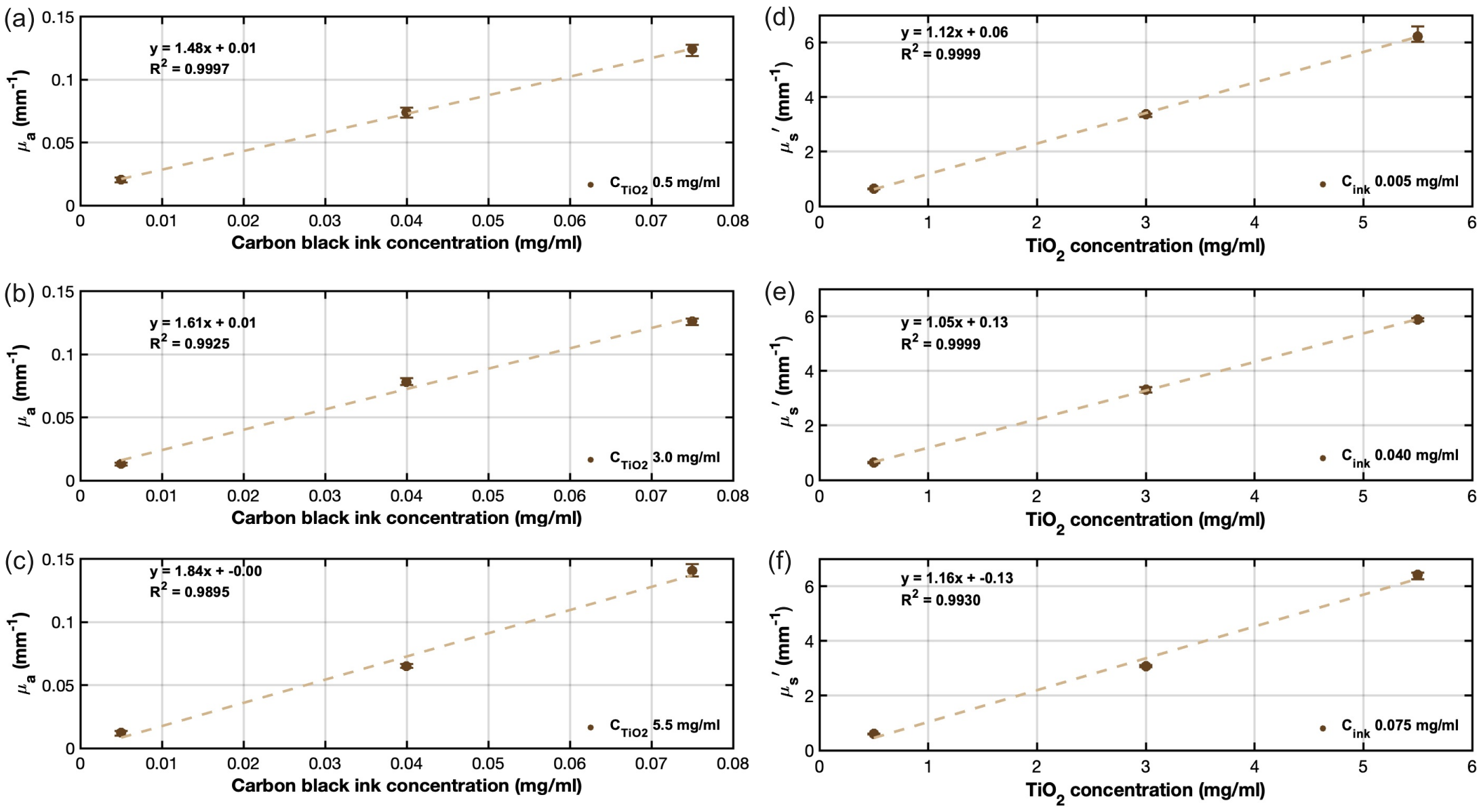

Fig.5 (a–c) In phantom set 3, for a fixed $TiO_2$ concentration, the absorption coefficient ($\mu_a$) increased linearly with the concentration of carbon black ink. (d–f) Similarly, for a fixed carbon black ink concentration, the reduced scattering coefficient ($\mu_s'$) increased linearly with $TiO_2$ concentration.

## 3.3 Fluorescent performances for InP/ZnS QDs and CdSe/ZnS QDs phantoms mimicking glioma

To minimise the influence of confounding factors such as the intrinsic autofluorescence of gel wax, spectrofluorometer noise, and environmental variability caused by inconsistent warm-up conditions of the instrument, a robust fluorescence quantification method was employed (Harada et al., 2022). Specifically, a linear fit was first performed on the measured fluorescence intensity values at 500 nm and 750 nm. The background fluorescence signal at 635 nm was then interpolated from this fitted line, as illustrated in Fig.6 (a). The fluorescence emission intensity of the phantom at this wavelength was calculated as the difference between the actual measured intensity at 635 nm and the interpolated value (background signal) from the fitted line. Fluorescence intensity was measured at four different locations on each sample, and the mean value was obtained by averaging the results from a single measurement session, ensuring consistency and accuracy across samples. This method demonstrates stable and repeatable results across multiple measurements, validating its effectiveness for fluorescence intensity quantification.

Under 405 nm excitation, phantom set 1(InP/ZnS QDs phantoms) exhibited a linear increase in fluorescence intensity at 635 nm with increasing QD concentrations, with an excellent coefficient of determination ($R^2 = 0.987$), as shown in Fig.6 (b). This set of phantoms provided a wide range of fluorescence intensity from $0.75 \times 10^6$ to $1.56 \times 10^6$, which successfully covered the range of PpIX fluorescence intensities measured in low-grade to high-grade gliomas ex vivo ($0.075 \times 10^6$ to $0.80 \times 10^6$, measured by the same method presented in this work) (Ségaud et al., 2024). However, these phantoms lost their fluorescence emission capability within seven days of fabrication, indicating an unstable photostability.

As shown in Fig.6 (c), the fluorescence intensity of the second set of phantoms (CdSe/ZnS QDs) remained stable over the first 12 weeks post-fabrication, demonstrating excellent long-term photostability, as shown in Table S1. After this period, a gradual decline in intensity was observed, indicating the onset of fluorescence degradation. Fig.6 (d) further illustrates that the fluorescence intensity at 635 nm increases linearly with increasing QD concentration, ranging from 0 to $1.45 \times 10^6$, with $R^2$ values between 0.984 and 0.995 across nine measurements over the same 12-week period. The consistency of this linear relationship across both time and concentration confirms the high photostability and reproducibility of the phantom fabrication, with minimal variation due to processing error.

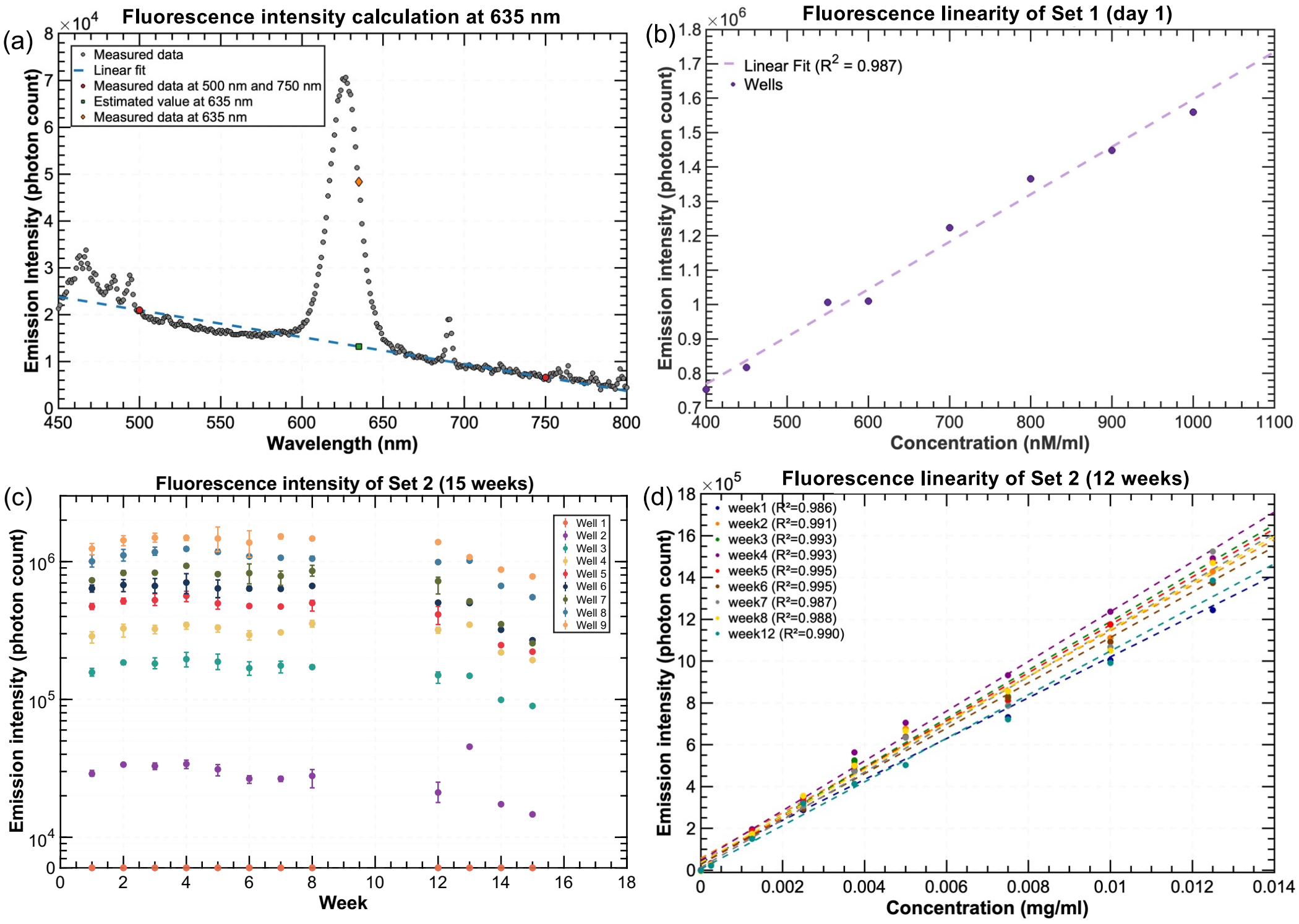

Fig. 6 (a) To reduce the impact of background autofluorescence and system variability, all spectrofluorometer measurements in the experiment were processed using a baseline correction method. Specifically, intensity values at 500 nm and 750 nm (red dots) were linearly fitted, and the interpolated value at 635 nm (blue dot) was taken from the fitted line. The final fluorescence intensity at 635 nm (orange dot) was calculated by subtracting this interpolated baseline value from the actual measured value, effectively eliminating background noise. (b) Fluorescence emission intensities of the first set of phantoms embedded with varying concentrations of InP/ZnS QDs, measured by a spectrofluorometer at 635 nm. A linear relationship is observed between QD concentration and fluorescence intensity, with a coefficient of determination ($R^2$) of 0.987. (c) Fluorescence emission intensities of the second set of phantoms containing varying concentrations of CdSe/ZnS QDs, measured weekly over 12 weeks post-fabrication at 635 nm. Linear fittings performed at each time point show excellent linearity between QD concentration and fluorescence intensity, with $R^2$ values ranging from 0.986 to 0.995. It should be noted that the fluorescence intensity of well 1 is labelled as 0 in this figure, since it contains no QDs. (d) Longitudinal fluorescence measurements of the second set of phantoms with varying CdSe/ZnS QDs concentrations, taken up to 15 weeks after fabrication. Each data point represents the average of four repeated measurements at different positions within the same phantom sample at 635 nm. Fluorescence intensity remains highly consistent across all samples during the first 12 weeks, demonstrating strong photostability. A gradual decline is observed beginning in week 13, with phantoms containing higher QD concentrations exhibiting more pronounced reductions.

## 3.4 Fluorescent performances for the CdSe/ZnS QDs phantoms mimicking different brain tumours

As shown in Fig.7 (a), phantom set 3 (CdSe/ZnS QDs) maintained relatively consistent fluorescence intensity measurements over a period of 8 weeks, demonstrating excellent photostability, with individual values shown in Table S1. Although this set of phantoms contained the same concentration of CdSe/ZnS QDs, their fluorescence intensities at a wavelength of 635 nm, measured by a spectrofluorometer, exhibited significant differences, as shown in Fig.7 (b). This discrepancy was attributed to the influence of the phantoms’ intrinsic optical properties on the emitted fluorescence of the QDs. Specifically, these phantoms contained different combinations of $TiO_2$ and carbon black ink at varying concentrations, which altered their optical characteristics.

To further investigate the impact of the phantoms’ intrinsic optical properties on the fluorescence performance of QDs, Fig.7 (c) shows that for phantoms with the same concentrations of carbon black ink, fluorescence intensity increased with the growth of the reduced scattering coefficient. Fig.7 (d) illustrates that, for phantoms with the same $TiO_2$ concentrations, fluorescence intensity decreased with the increasing absorption coefficient.

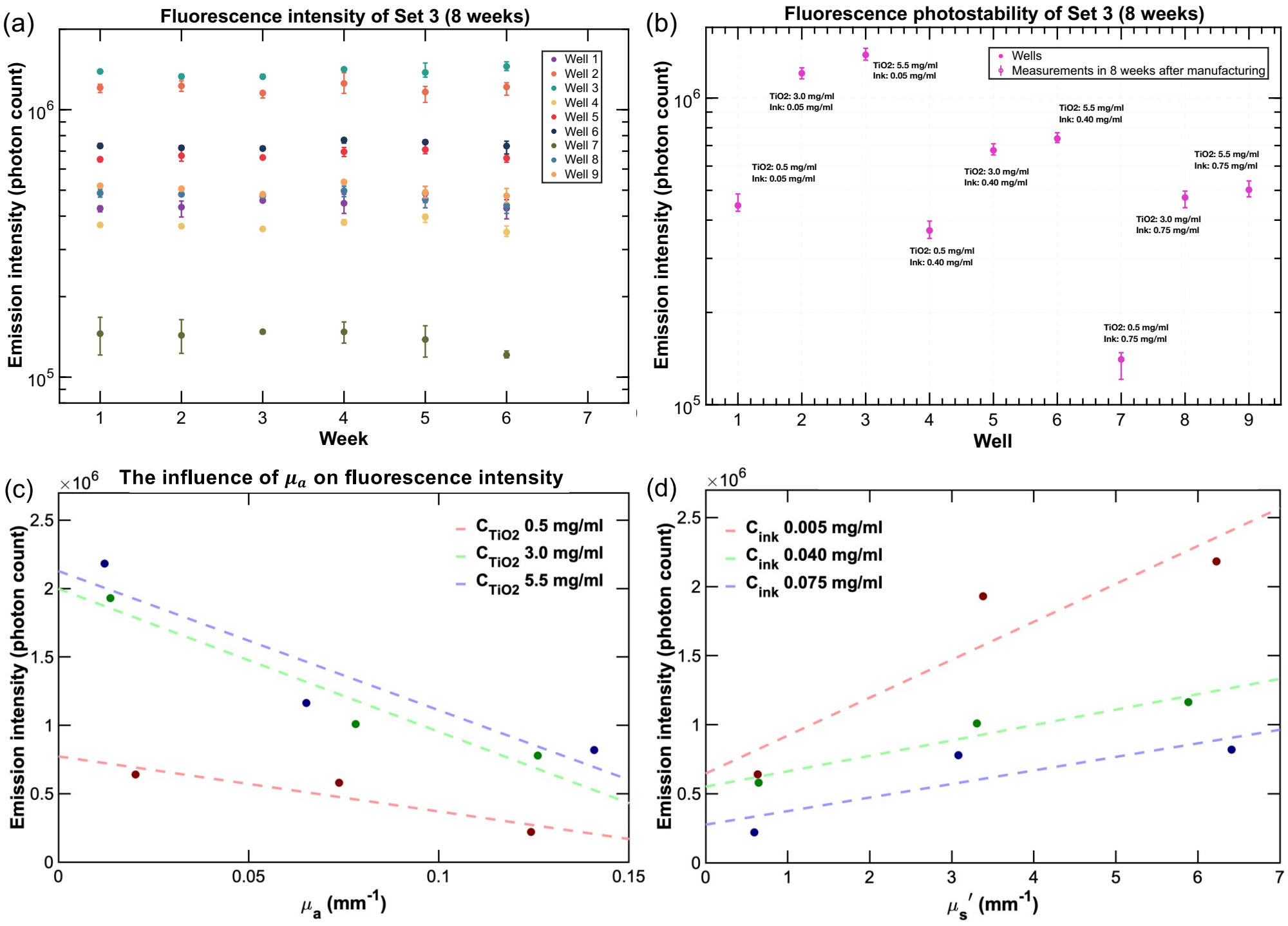

Fig. 7 (a) Fluorescence emission intensities of the third set of phantoms measured at 635 nm over 8 weeks post-fabrication. These phantoms were designed to mimic the optical properties of different brain tumour types. Although all samples contain the same concentration of CdSe/ZnS QDs, noticeable differences in fluorescence intensity are observed, likely due to differences in their bulk optical properties. Nevertheless, each phantom maintains highly consistent fluorescence signals over the entire 8-week period, indicating excellent stability. (b) Despite having identical QD concentrations, all samples show distinct fluorescence intensities. The small error bars across all time points further indicate stable fluorescence performance over the 8-week duration. (c) In the third set of phantoms, fluorescence intensity decreases with increasing absorption coefficients when $TiO_2$ concentration is held constant, suggesting that higher absorption reduces detectable QD fluorescence signals. (d) For phantoms with fixed carbon black concentration, fluorescence intensity increases with higher reduced scattering coefficients, indicating that increased scattering enhances the observed emission.

## 3.5 Phantoms application

Phantoms set 2 (CdSe/ZnS QDs phantoms) were evaluated using both the in-house MSI system and the neurosurgical microscope Kinevo 900, with each platform acquiring four repeated measurements. For the MSI system, fluorescence intensities were analysed from the 653 nm channel in the multispectral acquisition mode and from the red channel in the RGB mode. Linear fittings between the measured fluorescence intensity and QD concentration were performed, as shown in Fig.8 (a–b), where both the 653 nm channel and red channel of the MSI system demonstrated strong linearity, with $R^2 = 0.972$ and $R^2 = 0.950$. In addition, using the mean values of measurements, the SNR for both channels were calculated with the limit of detection (LOD) of 2. As illustrated in Fig. 8(d), for the 653 nm channel, the measured SNR exceeded the LOD from a QD concentration of 0.00500 nM/ml, and the red channel exceeded the LOD from 0.00375 nM/ml. Insets in Fig. 8(a-c) illustrate the captured or reconstructed phantom images of two representative devices. These grayscale images are displayed using the same intensity range (0 - 255) to facilitate consistent comparison.

For the surgical microscope measurements, fluorescence intensities were analysed from the red channel of the exported RGB images, and a linear fitting was performed with $R^2 = 0.853$, as shown in Fig.8 (c). In the fluorescence detection sensitivity test in Fig.8 (d), the Kinevo system achieved SNR values above the LOD from a QD concentration of 0.01000 nM/ml.

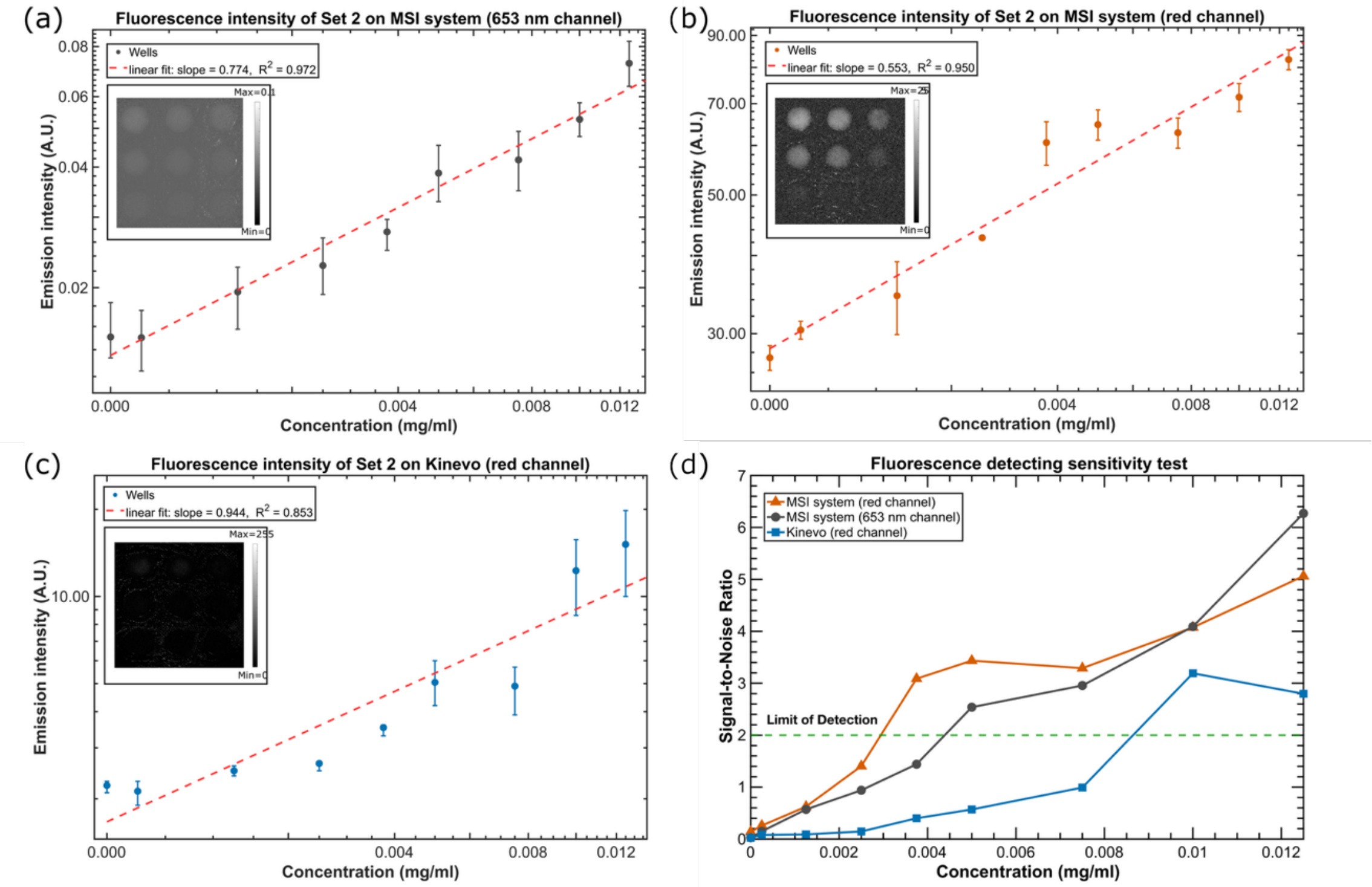

Fig.8 (a-c) Linear fittings between fluorescence intensity and QD concentrations. (a) Fluorescence quantification test of MSI system from the 653 nm channel in the multispectral acquisition mode with four repeated measurements. (b) Fluorescence quantification test of MSI system from the red channel in the RGB mode with four repeated measurements. (c) Fluorescence quantification test of Kinevo system from the red channel with four repeated measurements. (d) Fluorescence detecting sensitivity tests of MSI system and Kinevo performed by SNR with limit of detection. Insets in (a) – (c) are grayscale displays of captured or reconstructed phantom images of two representative devices, with identical intensity range for a direct visual comparison.

# 4. Discussion

## 4.1 Phantom development and characterisation

In this study, two sets of phantoms - one set of InP/ZnS QD phantoms (set 1) and one set of CdSe/ZnS QD phantoms (set 2), both with increasing QD concentrations - were successfully developed to mimic the realistic optical properties of brain gliomas at a wavelength of 635 nm. These phantoms generated a wide range of fluorescence intensities, which effectively cover the fluorescence intensity range of PpIX in glioma. This variability allows for the evaluation of the accuracy, noise floor, and saturation levels of PpIX fluorescence imaging systems. Notably, the CdSe/ZnS QD phantoms exhibited outstanding long-term photostability (weekly deviation from -25.56% to +19.82%), as shown in Table S1, over 12 weeks of measurements post-manufacturing. This is, to the best of our knowledge, the first quantified long-term photostability study for QD phantoms. However, the InP/ZnS QD phantoms had a significant drop in their fluorescence emission ability after seven days post-fabrication.

The third set of phantoms (set 3), developed with a fixed concentration of CdSe/ZnS QDs, successfully mimicked the optical properties of different brain tumours. These phantoms demonstrated exceptional fluorescence photostability over an eight-week measurement period. As shown in Table S1, the deviation of fluorescence intensity at 635 nm ranged from –13.91% to +9.03%. However, in spectrofluorometer measurements, each phantom displayed varying fluorescence intensities, which are attributed to their different optical properties. Further analysis revealed that an increased reduced scattering coefficient (higher $TiO_2$ concentrations) in the phantoms led to enhanced fluorescence intensity, whereas a higher absorption coefficient resulted in reduced fluorescence intensity. We suggest that this phenomenon can be explained by two main mechanisms. First, at the PpIX excitation band, $TiO_2$ particles increase light scattering, thereby extending the optical path length of excitation photons. This enhances their probability of interaction with QDs, ultimately producing stronger emission intensity. In contrast, higher ink concentrations increase photon absorption, reducing the fraction of photons available to excite PpIX, thus diminishing its fluorescence emission. Second, at the PpIX emission band, $TiO_2$ particles promote the exit of emitted photons from the phantom surface through enhanced scattering, further contributing to the detected increase in fluorescence intensity (Liang et al., 2024).

The fabrication of all three sets of phantoms followed a standardised protocol, which ensured high feasibility, accuracy, and reproducibility throughout the QD phantom production process. For the first two sets of phantoms, designed to replicate the optical properties of glioma, fluorescence intensities exhibited a linear increase with respect to QD concentrations. The linear correlation confirms the precision of the protocol in incorporating varying QD concentrations. Additionally, optical property measurements performed at three distinct locations on the phantoms revealed negligible variations in the data, as indicated by the minimal error bars shown in Fig.4 (a). This consistency further substantiates the homogeneity and reproducibility of the phantoms produced using the outlined protocol.

**Table 2** Solid fluorescent standardised phantoms reported in the literature and in this work, with their characteristics and functions.

| Target clinical contrast agent (Simulated) | Fluorophore | Tissue-equivalent optical properties | Testing Capabilities | | | | Fluorescence photostability (measured) | Reference |
| --- | --- | --- | --- | --- | --- | --- | --- | --- |
| | | | Concentration sensitivity | Depth sensitivity | Fluorescence quantification | Resolution | | |
| ICG | QDs 800 | Yes | Yes | Yes | Yes | Yes | N/A | Anastasopoulou et al., 2016 |
| ICG | S800 | Yes | N/A | N/A | N/A | N/A | 65 h continuous irradiation | Mannoh et al. 2025 |
| ICG | ICG | Yes | Yes | Yes | N/A | Yes | one month | Kanniyappan et al., 2020, |
| ICG | IR-125 | Yes | Yes | Yes | N/A | Yes | N/A | Ruiz et al., 2020 |
| ICG and PpIX | ICG and PpIX | N/A | Yes | N/A | N/A | N/A | N/A | Kulkarni et al., 2025) |
| PpIX | CdTe QDs | Yes | N/A | N/A | N/A | N/A | 34 weeks | Xie et al., 2019 |
| PpIX | InP/ZnS QDs | Yes | Yes | N/A | Yes | N/A | Quenched within 1 week | This work |
| PpIX | CdSe/ZnS QDs | Yes | Yes | N/A | Yes | N/A | 12 weeks | This work |

## 4.2 Photostability and fluorescence performance analysis

Surprisingly, the observed fluorescence emission of InP/ZnS QD phantoms deteriorated within seven days post-fabrication. To investigate the factors contributing to this degradation, control groups were established to examine the effects of ambient air and light exposure. As shown in Fig.9 (a), exposure to air leads to a significant decline in fluorescence intensity, which is likely attributed to oxidation. Additionally, light exposure was also found to affect fluorescence performance. Both of these effects have been described and verified in prior studies, as InP/ZnS QDs are prone to oxidation under air or light exposure, which introduces defect states at the core/shell interface or on the surface, creating non-radiative recombination pathways that result in fluorescence quenching (Baek et al., 2024).

However, it is important to note that the InP/ZnS QDs used in these phantoms were laboratory-developed materials designed for biomedical applications, characterised by their low toxicity and high biocompatibility, making them safe for both phantom fabrication and potential biological applications. Despite their limited photostability, these phantoms remain valuable for evaluating fluorescence imaging systems, particularly in determining fluorescence detection limits, as they can provide a wide range of quantitative fluorescence intensities.

By comparison, CdSe/ZnS QD phantoms demonstrated the expected photostability. Indeed, as detailed in Table 2, additional classes of QDs have been validated to provide durable fluorescence appropriate for PpIX and ICG surrogacy. Over 12 weeks, the fluorescence intensities of a second set of phantoms with varying CdSe/ZnS QD concentrations showed minimal deviations, confirming the suitability of these QDs for fabricating phantoms with long-term fluorescence stability. However, from the 13th week, a noticeable decline in fluorescence intensities was observed. The exact cause of this degradation remains unclear, despite rigorous control of all known experimental variables. Future studies will focus on identifying the underlying mechanisms. Therefore, careful consideration is required when using these QDs to fabricate phantoms intended to maintain stable fluorescence beyond three months.

It is worth noting that our study revealed the fluorescence intensity of QD phantoms could be affected by both the duration of blue light exposure and temperature. The fluorescence intensity of these phantoms increased with prolonged blue light exposure until reaching a stable maximum, as shown in Fig.9 (b). It was also observed that CdSe QD phantoms with higher concentrations of $TiO_2$ generally required a longer duration of blue light excitation to reach their maximum fluorescence intensity, as demonstrated in Fig.9 (c). Studies have shown that $TiO_2$ nanoparticles can quench the fluorescence of quantum dots via surface adsorption, which facilitates non-radiative energy transfer, while ligand replacement or target interaction can reverse this effect, indicating that the $TiO_2$-QDs interface plays a critical role in fluorescence modulation (Mu et al., 2014, Sharma et al., 2015, Shah et al., 2024). This may also explain why these phantoms require a certain duration of blue-light excitation before reaching their maximum fluorescence intensity. As shown in Fig.9 (d), higher phantom temperature resulted in lower fluorescence intensities in CdSe/ZnS QD phantoms. Presumably, the fluorescence attenuation of QDs with increasing temperature was mainly attributed to thermal quenching, where elevated thermal energy enhanced lattice vibrations and phonon-assisted carrier escape, thereby opening non-radiative relaxation pathways that compete with radiative recombination and reduce emission efficiency (Li and Yue, 2014). Furthermore, as shown in Fig.7 (d), the fluorescence peak of the CdSe phantoms exhibited a progressive redshift with increasing temperature. This phenomenon may be attributed to thermally induced bandgap narrowing and enhanced carrier–phonon interactions in quantum dots, which lead to a temperature-dependent red-shift accompanied by a reduction in fluorescence intensity (Li and Yue, 2014). All this highlights the importance of storing QD phantoms at a stable temperature and ensuring adequate and controlled blue light excitation before measurement.

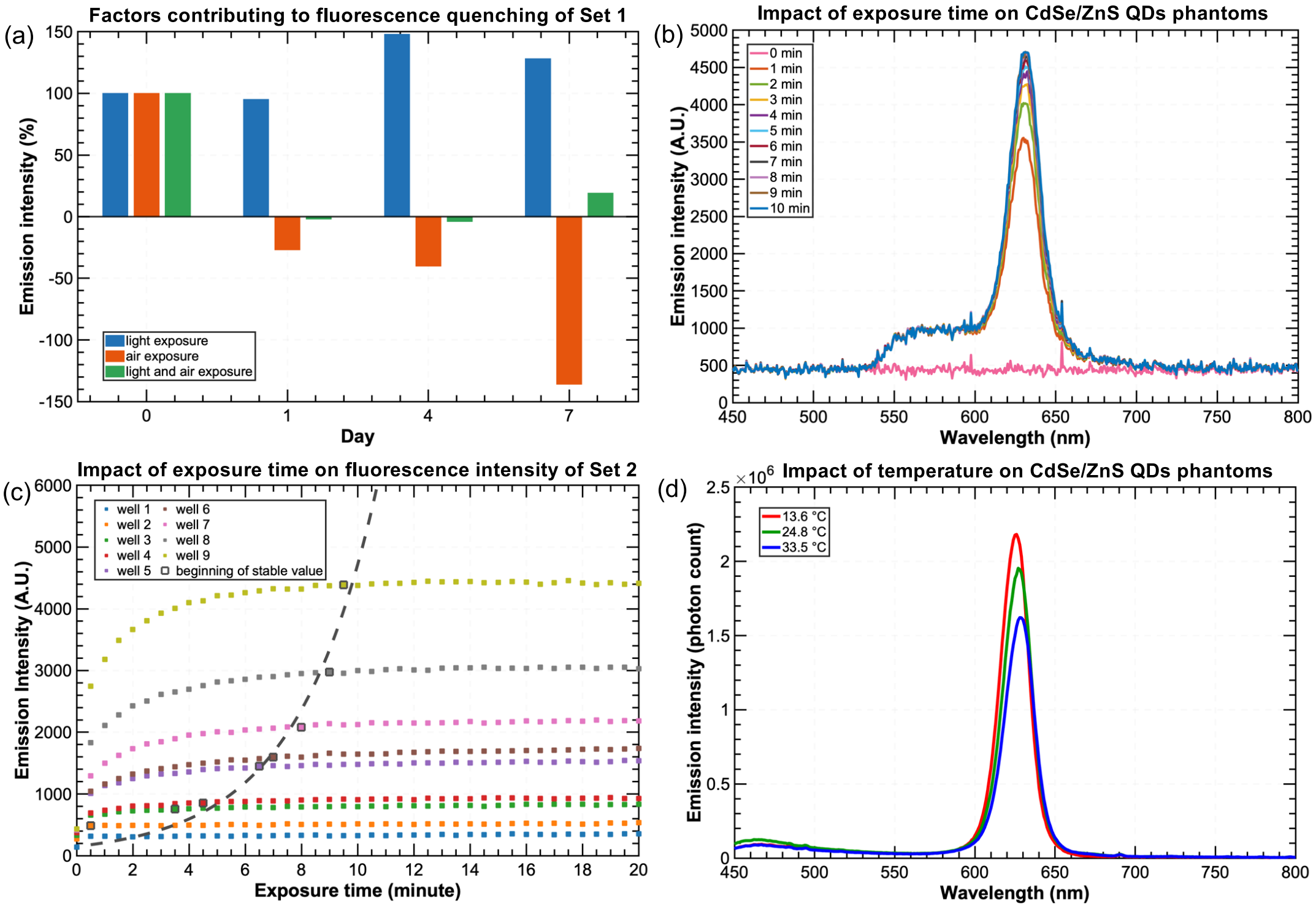

Fig.9 (a): Control groups are developed on InP/ZnS QD phantoms with functions of air exposure and light exposure to explore the reasons for InP/ZnS QD phantoms losing the ability to emit fluorescence. (b)Under blue-light excitation, the fluorescence intensity of CdSe QD phantoms increases progressively with excitation time until reaching a stable value. (c): Phantoms with higher CdSe QD concentrations require longer excitation times to achieve their maximum fluorescence emission intensity. (d)The fluorescence intensity of CdSe QD phantoms is markedly influenced by temperature, exhibiting higher intensity at lower temperatures, and a red-shifted emission with higher temperature.

## 4.3 Phantom assessment on PpIX detecting fluorescence imaging systems

The developed QDs phantoms were evaluated using a custom-designed multispectral imaging (MSI) system and a commercial neurosurgical microscope Kinevo 900 to validate their respective fluorescence detection capabilities. Measurements obtained from the 653 nm channel and red channel in RGB mode of the MSI system demonstrated a strong linearity between fluorescence intensity and QD concentration, confirming the strong quantitative fluorescence capability of the system as defined in the guidance by Pogue et al. 2023, shown in Fig.8 (a-b). In addition, the SNR derived from the MSI system’s red channel in RGB images demonstrated substantially higher fluorescence sensitivity,, enabling reliable detection at QD concentrations as low as 0.00375 nM/ml, as shown in Fig. 8(d). In contrast, the Kinevo microscope exhibited effective fluorescence discrimination from a QD concentration of 0.01000 nM/ml.

Despite these observations, all measurements were characterised by relatively low SNR values, and no saturation of the fluorescence signal was detected for either the MSI system or the Kinevo microscope. This behaviour is attributable to the timing of the experiments, which were conducted approximately nine months after fabrication of this set of phantoms. As outlined earlier in the report, the functional fluorescence emission lifetime of the CdSe/ZnS QD phantoms is approximately 12 weeks (around three months). Consequently, the reduced SNR can be attributed to the time-dependent decline in the phantoms’ fluorescence emission capacity. Importantly, although the absolute signal levels were diminished, the phantoms remained suitable for cross-system comparison because both imaging systems were interrogated with the phantoms with same state at the time of measurements. This ensures that relative performance differences, such as detection thresholds and linearity, remain valid and interpretable, thereby providing meaningful insight into the comparative sensitivity of the two systems.

To further establish these phantoms as standardized references for determining the sensitivity range of fluorescence imaging systems, it is essential to extend their evaluation across other fluorescence imaging systems. Such studies would facilitate a comprehensive assessment of phantom performance and enable comparative analyses of the technical specifications and applicability of various fluorescence imaging systems (Ochoa et al., 2023, Kriukova et al., 2025).

### 4.4 Improvement and future work

In this study, gel wax-based solid phantoms incorporating two types of QDs were systematically investigated and developed. Although CdSe/ZnS QD phantoms exhibited excellent fluorescence photostability over 12 weeks, alternative QD formulations are being explored to identify those capable of maintaining stable fluorescence emission over extended durations (potentially exceeding one year), thereby facilitating their application in the calibration of fluorescence imaging systems. Moreover, ongoing research is focused on quantifying the influence of phantom depth on QD fluorescence performance. This work aims to establish a quantitative 3D QD solid phantom, enabling spatially resolved assessments of a fluorescence imaging system’s capability to accurately quantify fluorescence signals.

Furthermore, while the fabrication protocol employed in this study demonstrated reasonable precision and reproducibility, the production of a single phantom containing nine wells required a minimum of 20 hours. However, once the QD concentration and the composition of optical property-matching agents are optimised, integrating this process with advanced 3D printing techniques could mitigate manual variability and enhance fabrication efficiency. As demonstrated in prior studies, functional optical phantoms with complex 3D geometries can be fabricated by incorporating fluorescent agents at defined concentrations, along with absorbers and scattering materials, into the printable base matrix before the 3D printing process (Dempsey et al., 2017, LaRochelle et al., 2023). Future efforts should focus on refining the manufacturing workflow while ensuring precision, with an emphasis on integrating phantom fabrication into industrial-scale production pipelines to explore its potential for commercialisation.

## 5. Conclusions

This study presents the first successful development of QD-based phantoms that precisely simulate the realistic optical properties of gliomas and other brain tumours, and the quantitative fluorescence characteristics of protoporphyrin IX (PpIX) observed intraoperatively during surgery. Both InP/ZnS and CdSe/ZnS QD phantoms provided a wide fluorescence intensity range with strong linearity to QD concentration, enabling rigorous evaluation of PpIX-detecting fluorescence imaging systems. Notably, CdSe/ZnS phantoms exhibited robust photostability, maintaining stable emission for over 12 weeks post-fabrication—the longest reported PpIX brain tumour phantoms to date. In addition, these QD phantoms demonstrate significant potential for evaluating the fluorescence detection sensitivity and fluorescence-quantification performance of PpIX-detecting fluorescence imaging systems. By systematically investigating the influence of intrinsic optical properties on fluorescence emission, this work establishes a reproducible and accurate fabrication protocol for standardised, tissue-mimicking PpIX fluorescent phantoms. These findings offer a valuable evaluation platform for fluorescence quantification studies and for advancing the development and clinical translation of intraoperative fluorescence imaging for glioma surgery and beyond. Future work will focus on exploring bespoke QDs, simplifying fabrication, extending compatibility with diverse imaging systems, and integrating with 3D printing to produce anatomically realistic, quantifiable brain phantoms.

### Acknowledgments

This work was supported by the Royal Academy of Engineering [RF/2122/21/354] and by core funding from the EPSRC DTP [EP/W524475/1]. SS, ME, TV, and JS are supported by the Wellcome Trust under their Innovation Award program (WT223880/Z/21/Z).